%% file: smalldata_similarity.tex
\input{setup/_setup}

\usepackage{pdfpages}

\title{The Similarity Chain: A Specification Protocol for Data Integration}

\author{%
  Max Behrens\textsuperscript{1,2,8,*}, Nils Kober\textsuperscript{3}, Maryam Farhadizadeh\textsuperscript{2,4},
  Hannah Habenicht\textsuperscript{5}, Maren Hackenberg\textsuperscript{1,2},\\
  Fabian Kabus\textsuperscript{1,2}, Nana Kwarteng\textsuperscript{1,2},
  Michelle Pfaffenlehner\textsuperscript{1,2}, Clemens Sch\"achter\textsuperscript{1,2},\\
  Harald Binder\textsuperscript{1,2}, Nadine Binder\textsuperscript{2,4,7}, Johannes Hertel\textsuperscript{6,7}\\[2ex]
  \parbox{0.9\linewidth}{\small\centering
  \textsuperscript{1}Institute of Medical Biometry and Statistics, Faculty of Medicine and Medical Center, University of Freiburg, Freiburg, Germany\\
  \textsuperscript{2}Freiburg Center for Data Analysis, Modeling and AI, University of Freiburg, Freiburg, Germany\\
  \textsuperscript{3}Mathematical Institute, University of Freiburg, Freiburg, Germany\\
  \textsuperscript{4}Institute of General Practice / Family Medicine, Faculty of Medicine and Medical Center, University of Freiburg, Freiburg, Germany\\
  \textsuperscript{5}Department of Biometry and Environmental System Analysis, University of Freiburg, Freiburg, Germany\\
  \textsuperscript{6}Department of Psychiatry and Psychotherapy, University Medicine Greifswald, Greifswald, Germany\\[1ex]
  \textsuperscript{7}Senior author\\
  \textsuperscript{8}Lead contact\\[1ex]
  \textsuperscript{*}Correspondence: max.behrens@uniklinik-freiburg.de}%
}

\date{December 1, 2026}

\begin{document}

\maketitle

\input{content/00_abstract/abstract}
\input{content/01_introduction/_introduction}

\input{content/02_similarity_chain/_similarity_chain}

\input{content/03_working_the_chain/_working_chain}

\input{content/05_validation/_validation}

\input{content/07_discussion/_discussion}

\input{content/08_resource_availability/resource_availability}
\input{content/09_declarations/declarations}

\printbibliography

\clearpage\includepdf[pages=-]{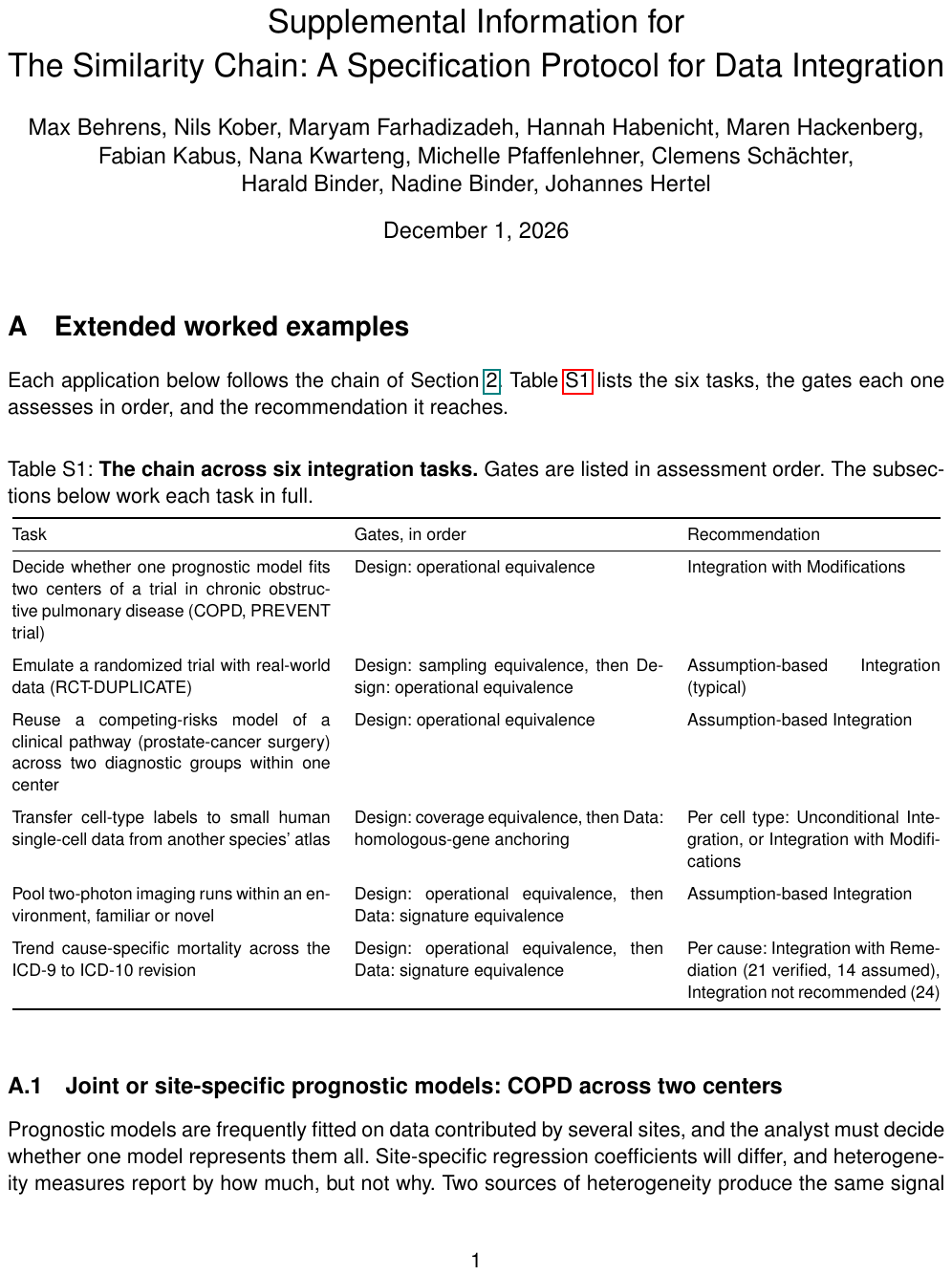}

\end{document}

%% file: setup/_setup.tex
\input{setup/setup_general}
\input{setup/custom_commands}

%% file: setup/setup_general.tex
\documentclass[11pt]{article}

\usepackage[scaled]{helvet}

\usepackage[T1]{fontenc}
\usepackage{xcolor}
\usepackage{booktabs,tabularx,multirow, amsmath}
\newcolumntype{Y}{>{\raggedright\arraybackslash}X}

\renewcommand{\eqref}[1]{Eq.~(\ref{#1})}

\usepackage[backend=biber,style=numeric,sorting=none]{biblatex}
\DeclareFieldFormat{titlecase}{\ifcurrentfield{title}{\MakeSentenceCase*{#1}}{#1}}
\AtEveryBibitem{\clearlist{language}}
\AtBeginEnvironment{table}{\setlength{\belowcaptionskip}{6pt}}
\usepackage{graphicx}
\usepackage{tikz}
\usetikzlibrary{arrows.meta, positioning, shapes.geometric}
\usepackage{hyperref}
\usepackage{mathabx}
\usepackage{mathtools}
\usepackage{amsthm}

\usepackage{amsfonts}
\usepackage{bm}
\usepackage{bbm}

%% file: setup/custom_commands.tex
\input{setup/commands_math_stochastics_general}

%% file: setup/commands_math_stochastics_general.tex
\newcommand{\mcal}[1]{\mathcal{#1}}

\newcommand{\mbb}[1]{\mathbb{#1}}

\newcommand{\R}{\mbb{R}}

\newcommand{\N}{\mbb{N}}

\DeclarePairedDelimiter\pars{(}{)} %
\DeclarePairedDelimiter\braces{ \{ }{ \}}

\newcommand{\st}{\,:\,}
\NewDocumentCommand{\set}{mg}{
  \IfNoValueTF{#2}
    {\braces*{#1}} %
    {\braces*{#1 \st #2}} %
}

\renewcommand{\epsilon}{\varepsilon}

\NewDocumentCommand{\seq}{mmg}{
  \IfNoValueTF{#3}
    {\pars{{#1}_{#2}}_{{#2} \in \N}} %
    {{#1}_{#2}, \dots, {#1}_{#3}}     %
}

\NewDocumentCommand{\seqpair}{mmmg}{
  \IfNoValueTF{#4}
    {\pars{\pars{{#1}_{#3}, {#2}_{#3}}}_{#3 \in \N}} %
    {\pars{{#1}_{#3}, {#2}_{#3}}, \dots, \pars{{#1}_{#4}, {#2}_{#4}}} %
}

\NewDocumentCommand{\toinf}{g}{
  \IfNoValueTF{#1}
    {\to \infty} %
    {\to \infty \text{ for } {#1} \to \infty} %
}

\NewDocumentCommand{\toval}{mgg}{
  \IfNoValueTF{#2}
   {
     \to {#1} %
   }
   {
     \IfNoValueTF{#3}
     {
         \to {#1} \text{ for } {#2} \to \infty %
     }
     {
         \to {#1} \text{ for } {#2} \to {#3} %
     }
   }
}

\NewDocumentCommand{\limn}{O{n}O{\infty}}{\lim_{{#1}\to {#2}}}

\DeclareMathAlphabet{\mymbb}{U}{BOONDOX-ds}{m}{n}
\NewDocumentCommand{\ind}{gg}{
  \IfNoValueTF{#1}
    {\mymbb{1}}  %
    {
      \IfNoValueTF{#2}
        {\mymbb{1}_{#1}}  %
        {\mymbb{1}_{#1}\pars{#2}}  %
    }
}

\newcommand{\est}{\hat}

\NewDocumentCommand{\emp}{og}{
  \IfNoValueTF{#1}
    {\est{\mbb{P}}}  %
    {\est{#1}}  %
  \IfNoValueTF{#2}
    {_n}  %
    {_{#2}}  %
}

%% file: content/00_abstract/abstract.tex
\abstract{

Researchers often combine data from multiple sources, whether to build a model, synthesize evidence across studies, replicate findings, or borrow external controls. Each task implicitly relies on similarity assumptions between sources. Yet, workflows often assess the similarities that are convenient to measure, so task-critical dissimilarities go unnoticed. We introduce the similarity chain, a protocol in which the analytical task steers the similarity assessment and flags assumptions whose violation invalidates later checks unless a remediation restores comparability. In two plasmode studies, we injected known differences into real data and measured the bias each caused. Agreement-based checks missed differences shared by all sources, which caused the most bias. The chain caught every biasing difference that the documentation or coding recorded. Unaided analysts in a pilot often missed required checks. We release a task catalog, reference catalogs, and an AI agent skill that turns similarity assumptions into reportable artifacts for transparent, reproducible integration.

}

%% file: content/01_introduction/_introduction.tex
\section{Introduction}
\input{content/01_introduction/introduction_general}

%% file: content/01_introduction/introduction_general.tex
Data integration, i.e., combining data or evidence from several sources in one analysis, is ubiquitous in empirical research. Researchers pool datasets from multiple sites \cite{Riley2010}, borrow from historical controls \cite{Pocock1976, Viele2014}, combine randomized and real-world evidence \cite{Colnet2024}, or integrate single-cell data across laboratories and species \cite{Luecken2022}. In every form, the validity of the result depends on the claim that the datasets being combined are similar enough for the task at hand, and that claim is usually implicit. The pressure to integrate is most acute when samples are small, which holds true for a broad range of pivotal study designs. Trials for rare diseases enroll a median of 29 patients \cite{Bell2014}, far fewer than the several hundred that standard designs assume \cite{EMA2006small, Hilgers2016}. Early-phase dose-finding studies treat some 20 to 30 patients in total \cite{iasonos_2008}, and animal experiments are designed to use as few animals as possible \cite{festing_2002}. When a single study is insufficient for the intended analysis, integrating \emph{similar} data is the standard path to a feasible design.
The critical question is whether the similarity claim that underlies data integration can be justified, given that statistical tests of it depend on sample size and often lack power \cite{Imai2008, higgins_quantifying_2002}. In large samples a wrong assumption may be caught empirically. However, in small samples, the data that motivate borrowing are the same data that lack the power to detect a wrong similarity claim, so the empirical safeguard largely collapses. A safeguard that works in both regimes is to specify explicitly what \emph{similar enough} means. What is missing is a structure that ties the choice of a similarity check to the analytical task it is meant to support, rather than leaving researchers to check whatever is most readily available.

Existing formal frameworks begin one step later. Transportability results specify when a causal quantity can be carried from one population to another \cite{Bareinboim2016}, and generalizability reviews organize the estimators available for particular tasks \cite{Degtiar2023, Colnet2024}. Both start once the contexts are accepted as different, and the work is then to correct for the difference. Neither asks whether the contexts are similar enough for the analysis to be attempted at all. That question comes first, and it is usually settled informally. This paper treats the transport setting as an extension rather than as its subject.
Evidence synthesis comes closest to asking this question formally. Systematic reviews define which studies count as comparable before pooling them and limit the interpretation where dissimilarity cannot be explained \cite{page_prisma_2021, oconnor_defining_2008, thompson_explaining_1999, imrey_limitations_2020}, and the widely endorsed PRISMA statement asks reviews to report it \cite{page_prisma_2021}. But the discipline is tied to the vocabulary of meta-analysis: eligibility criteria and statistical heterogeneity. Pooling data sources and borrowing controls depend on the same comparability criteria. Yet outside evidence synthesis, comparability is usually defended after the analysis rather than specified beforehand as a condition for it.
Parts of a toolbox for structured similarity assessment already exist. Pocock set out conditions for combining a historical control group with a new trial, among them the same organization, comparable eligibility and comparable outcome definitions \cite{Pocock1976}. These conditions are the closest ancestor of what we propose, but they form a flat list in which any failure counts the same as any other. Reporting guidelines such as STROBE \cite{vonElm2007} and TRIPOD \cite{Collins2015} fix what an analyst must disclose, not what to check. Measurement invariance testing asks whether an instrument measures the same construct in the same way across groups \cite{Vandenberg2000}, but it has not been carried into data integration across heterogeneous sources, where the construct is often observed rather than latent. In time-to-event analysis, we have developed formal tests of the similarity of competing-risks models and applied them to clinical pathways \cite{binder2022similarity, mollenhoff2024testing,lange2026testing}. Recently, Van Calster et al.\ asked for a structured way to assess how the performance of a prediction model depends on its setting \cite{VanCalster2023}. We supply such a structure for combined data.

We propose the \emph{similarity chain}, a specification protocol in which the analytical task is stated first and then determines what has to be assessed, in what order. Stating the task fixes which types of similarity carry the claim (design, data or model), the condition each must satisfy, and the check that makes it assessable. The chain's task-first logic mirrors target trial emulation \cite{hernan_bigdata_2016, hernan_target_2022}, which specifies \emph{what} is being estimated before the method is chosen. The similarity chain specifies \emph{whether} the contexts being combined are similar enough for that estimation to proceed. 
Completing the chain yields a recommendation about the proposed integration, together with a record of which conditions were met, which were assumed, and what evidence would change the recommendation. Without a protocol, similarity is judged case by case, and no such record remains. We release the chain as a resource: catalogs of common tasks and of the conditions and checks each task requires, and an agent skill (instructions for an AI assistant) that produces the record from a researcher's description of the task.
Section~2 sets out the chain and argues that the order of assessment means two different things: a gate must be assessed first, because a failed gate makes the later checks meaningless, while among the remaining checks the order is a convention that only keeps reports comparable. Section~3 works the chain through on a meta-analysis of clozapine safety. Section~4 tests the protocol in two simulations on real data and a user study, and Section~5 discusses how to report an integration claim and what remains open. The supplemental information holds the catalogs, six further applications and the details of every validation study.

%% file: content/02_similarity_chain/_similarity_chain.tex
\section{The Similarity Chain}
\label{sec:similarity_chain}

\input{content/02_similarity_chain/similarity_chain}
\input{content/02_similarity_chain/gate_logic}
\input{content/02_similarity_chain/chain_recommendation}

%% file: content/02_similarity_chain/similarity_chain.tex
The similarity chain has four links: (1) the analytical task, (2) the similarity subspaces (types of similarity) the task selects, (3) a condition each subspace must satisfy, and (4) a dissimilarity function that makes each condition assessable. Figure~\ref{fig:similarity-chain-overview} illustrates the chain with its links. Sections~\ref{sec:general_task} to~\ref{sec:general_function} describe each link in more detail, and a recommendation is the result of the chain: it follows from the status each condition receives (Section~\ref{sec:recommendation}). The first link, the analytical task, specifies the integration goal, such as pooling cohorts, meta-analyzing summary statistics, or replicating a finding. It comes first as it fixes the rest: it determines the subspaces that carry the similarity condition, the order in which they are assessed, and which of them act as gates, i.e., subspaces that must pass before the others are assessed (Section~\ref{sec:gate_logic}). 

\input{content/02_similarity_chain/figure_chain_overview}

\subsection{Analytical task}
\label{sec:general_task}

The chain begins with the analytical task, stated together with the decision its result will inform, because that decision is what the remaining links must serve. The task is stated first, and every later link is derived from it. This is in contrast to common workflows that typically run the other way, beginning with the dissimilarity function (``we calculated covariate overlap'') and inferring the justification for integration from the result. The task also fixes how large a difference between the sources is relevant: the more consequential the decision, the smaller the difference it can absorb. Syntheses may share a name and a method yet answer to different decisions, so it is the decision rather than the name that determines how similar the sources must be. Two tasks can therefore use the same dissimilarity function and differ only in the difference they treat as relevant. For example, a synthesis that supports a treatment recommendation requires a narrower distribution of true effects (the effects the trials would show without sampling error) than one that flags a candidate signal for further study, although both are called a meta-analysis. Not every task engages every subspace, and the supplemental information maps twenty integration tasks, from pooling cohorts to annotating cells with a reference atlas, to their sequences (Section~B). \emph{Similar enough} has no meaning independent of the task it is meant to support.

\subsection{Similarity subspaces}
\label{sec:general_subspace}

We distinguish three subspaces. First, the design similarity, which captures the research process, i.e., how constructs are operationalized, how participants are sampled, and what eligibility criteria apply. Second, the data similarity, which concerns the distributions of the recorded variables, i.e., whether covariates overlap, whether dependence structures are preserved, or whether missingness patterns are comparable. The observations estimate these distributions, and small samples estimate them poorly. Third, model similarity, which considers whether the relationship a model encodes, i.e., an estimated prediction rule, a causal mechanism, or a theoretically postulated structure, carries from one context to the other. It also covers whether a summary the model produces is adequate for the decision the task informs, a condition we call \emph{synthesis adequacy} (Section~\ref{sec:chain_condition}). It does not ask whether the model is correct. Within each subspace, the catalog distinguishes subcategories; a task selects the subcategories it requires, and the subspace is the coarser label.

A light formal notation makes explicit what each step of the chain refers to, so that a similarity assessment can be specified before the analysis, reviewed by others, and compared across domains. To this end, we represent the attributes of a data source in a product space $\mcal{X} = \bigtimes_{i \in I} \mcal{X}_i$, where each factor $\mcal{X}_i$ captures one attribute, for example $\R$ for a continuous parameter, $\{1,\ldots,k\}$ for a categorical design choice, or a space of probability measures. A similarity subspace $\tilde{\mcal{X}} = \bigtimes_{i \in J} \mcal{X}_i$, with $J \subset I$, collects the attributes one type of similarity is concerned with. The three subspaces can diverge in practice: two sources may be design-similar but data-dissimilar (same protocol, different populations), or data-similar but model-dissimilar (overlapping covariates, different predictor effects). They cover the aspects most commonly relevant for data integration without being an exhaustive taxonomy, and task- or domain-specific assessments may add further subspaces.

Notably, an assessment aimed at the wrong subspace can pass while the problem that matters goes unexamined \cite{Bareinboim2016, Degtiar2023}, as when baseline characteristics are compared but the task needs agreement on how the outcome is defined. In the supplemental information, we propose rules for assigning a property to a subspace and for using a measure from one subspace as evidence in another (Section~C.1).

\subsection{Similarity conditions}
\label{sec:general_condition}

Each selected subspace carries a condition: a plain-language requirement that must hold for the similarity claim to be sound. Examples are \emph{operational equivalence} (outcomes and exposures are defined and measured the same way across sources) and \emph{predictive exchangeability} (a model's predictions remain reliable in all sources). Other tasks call on other conditions, such as \emph{sampling equivalence} (both studies sample from the same target population) or \emph{structural causal similarity} (the same variables are causally connected in both settings). The supplemental information lists them by subspace (Section~C).

A similarity condition is stated in natural language rather than as a mathematical expression, so that domain experts, not only statisticians, can judge its plausibility. Knowing that the design subspace is relevant does not yet say what the analyst should check. The condition does.

A condition states what the task \emph{requires} for successful data integration, whether or not the data at hand can support it. Many conditions cannot be fully checked from the available evidence and must be stated as assumptions. Only a condition that is stated explicitly can be reviewed and contested \cite{vonElm2007, Collins2015}.

\subsection{Dissimilarity functions and the feasibility boundary}
\label{sec:general_function}

The dissimilarity function states how it is ascertained whether the similarity condition holds. It makes the condition assessable by reducing it to a quantity that can be computed and reported. Formally, a dissimilarity function is a nonnegative function $d: \tilde{\mcal{X}} \times \tilde{\mcal{X}} \to \R$ with $d(x,x) = 0$ that, in contrast to a metric, need not be symmetric or satisfy the triangle inequality. It can be quantitative (e.g., a distributional distance), qualitative (e.g., a protocol review), or a structured expert judgment.

The evidence it draws on can come from documentation, which includes published studies of the sources, or from the observations. Design conditions are often assessed from documentation, by comparing codebooks, protocols or variable dictionaries, whereas data and model conditions are usually assessed from the observations. The two kinds of evidence arrive at different times. A condition assessed from documentation can be evaluated before a single record is read. A condition assessed from observations cannot, and in small samples it can be hard to resolve.

Each assessment receives one of three statuses: \emph{met} (the evidence establishes the condition), \emph{assumed} (the evidence cannot establish it), or \emph{not met} (the evidence establishes a relevant difference). A difference is relevant when it would change the decision that the task informs. The analyst states the smallest relevant difference before the check. The threshold must be justified by the decision the task informs and recorded in the report, so that a reviewer can contest it; where no threshold can be justified, the condition is assumed rather than met. Documents that agree can establish a condition. A check on the observations establishes it only if the check had the power to detect a relevant difference. A check that finds no difference without this power leaves the condition assumed. Formal tests of model similarity, which we developed in earlier work \cite{binder2022similarity,mollenhoff2024testing,lange2026testing}, take a difference of at least the margin as the null hypothesis. A rejection then establishes the condition with asymptotic error control, and a non-rejection leaves it assumed. Related similarity tests exist beyond event-history outcomes, for dose-response similarity in multiregional clinical trials, for scalar ergodic diffusions, and for single-population ancestry in admixture models \cite{dette_testing_2025, brutsche_sharp_2024, dette_testing_2026}.

At this link the researcher meets the \emph{feasibility boundary} between what the evidence can settle and what must be assumed. Three cases are possible. First, the dissimilarity function reflects explicit evidence that a condition is not met. In this case, the similarity chain will recommend against integration as it stands, or name a remediation or a modification (Section~\ref{sec:recommendation}). Second, neither the documentation nor the sampled data is sufficient to evaluate the dissimilarity function. Here, for going ahead with data integration, assumptions must be made on the grounds of plausibility and must be made explicit. Thus, the similarity chain would recommend Assumption-based Integration. Analysts should also, where possible, quantify how conclusions derived from the data integration may be affected if the corresponding assumptions would be violated \cite{dahabreh2023sensitivity}. Third, the dissimilarity function can demonstrate direct evidence in support of a condition. If every condition identified as relevant can be backed up, unconditional integration will be recommended by the similarity chain.

An acceptable level of dissimilarity is relative to the task. Similarity judged against that level is not transitive in general. Thus, every pair of sources the analysis relies on has to be assessed. Assessing every pair is necessary but not sufficient: some conditions concern all sources at once. The catalog marks them as set-level, no pairwise comparison can detect them, and they therefore need a dissimilarity function that takes all sources at once (Section~C.2). The dissimilarity function comes last because it has a coherent interpretation only once the condition is stated, the condition is meaningful only within its subspace, and the subspaces are selected by the task.

%% file: content/02_similarity_chain/figure_chain_overview.tex
\begin{figure}[t!]
\centering
\resizebox{\textwidth}{!}{%
\begin{tikzpicture}[>=Stealth]

\tikzset{
    arr/.style={->, line width=0.9pt},
    greyarr/.style={->, line width=0.9pt, black!35},
    plabel/.style={font=\sffamily\footnotesize\bfseries, text=black!50},
    every node/.append style={execute at begin node={\hyphenpenalty=10000\exhyphenpenalty=10000}},
}

\node[font=\sffamily\footnotesize\bfseries, text=black!40, anchor=north east]
    at (-0.4, 1.4) {1};
\node[font=\sffamily\scriptsize, text=black!40, anchor=north east, text width=2.4cm, align=right]
    at (-0.4, 0.85) {Define the\\integration goal};

\node[font=\sffamily\footnotesize\bfseries, text=black!40, anchor=north east]
    at (-0.4, -0.7) {2};
\node[font=\sffamily\scriptsize, text=black!40, anchor=north east, text width=2.4cm, align=right]
    at (-0.4, -1.25) {Select subspaces\\and their order};

\node[font=\sffamily\footnotesize\bfseries, text=black!40, anchor=north east]
    at (-0.4, -2.2) {3};
\node[font=\sffamily\scriptsize, text=black!40, anchor=north east, text width=2.4cm, align=right]
    at (-0.4, -2.75) {State a condition};

\node[font=\sffamily\footnotesize\bfseries, text=black!40, anchor=north east]
    at (-0.4, -3.4) {4};
\node[font=\sffamily\scriptsize, text=black!40, anchor=north east, text width=2.4cm, align=right]
    at (-0.4, -3.95) {Check it,\\classify result};

\node[font=\sffamily\scriptsize, text=black!40, anchor=north east, text width=2.4cm, align=right]
    at (-0.4, -6.3) {Derive recommendation\\from pattern\\of statuses};

\draw[rounded corners=4pt, line width=0.9pt, fill=black!6]
    (0, 0) rectangle (14.0, 1.5);
\node[font=\sffamily\large\bfseries, anchor=base] at (7.0, 0.95)
    {Analytical Task};
\node[font=\sffamily\footnotesize, text=black!60, anchor=base, text width=13cm, align=center]
    at (7.0, 0.3)
    {The integration goal (e.g.\ pool cohorts, meta-analyze, replicate finding)};

\draw[rounded corners=5pt, black!20, line width=0.7pt]
    (-0.3, -0.35) rectangle (14.3, -5.2);

\def\cardtop{-0.55}
\def\cardbot{-5.0}

\def\hTop{-0.67}
\def\hBot{-1.25}
\def\descY{-1.45}
\def\cBarT{-2.3}
\def\cBarB{-2.7}
\def\cLblY{-2.5}
\def\cExY{-2.8}
\def\dBarT{-3.5}
\def\dBarB{-3.9}
\def\dLblY{-3.7}
\def\dExY{-4.0}

\draw[rounded corners=3pt, line width=1.3pt, double, double distance=1.2pt]
    (0, \cardtop) rectangle (4.0, \cardbot);
\fill[black!10, rounded corners=1pt] (0.15, \hTop) rectangle (3.85, \hBot);
\node[font=\sffamily\normalsize\bfseries] at (2.0, -0.96) {Design};

\node[font=\sffamily\scriptsize, text=black!45, anchor=north west, text width=3.4cm]
    at (0.3, \descY) {Protocols, measurement,\\operationalization};

\fill[black!45] (0.15, \cBarT) rectangle (0.27, \cBarB);
\node[font=\sffamily\scriptsize\bfseries, text=black!70, anchor=west] at (0.4, \cLblY) {Similarity condition};
\node[font=\sffamily\scriptsize\itshape, text=black!40, anchor=north west, text width=3.3cm]
    at (0.4, \cExY) {e.g.\ ``Same outcome definition''};

\fill[black!45] (0.15, \dBarT) rectangle (0.27, \dBarB);
\node[font=\sffamily\scriptsize\bfseries, text=black!70, anchor=west] at (0.4, \dLblY) {Dissimilarity function};
\node[font=\sffamily\scriptsize\itshape, text=black!40, anchor=north west, text width=3.3cm]
    at (0.4, \dExY) {e.g.\ protocol review};

\draw[rounded corners=3pt, line width=0.8pt]
    (5.0, \cardtop) rectangle (9.0, \cardbot);
\fill[black!10, rounded corners=1pt] (5.15, \hTop) rectangle (8.85, \hBot);
\node[font=\sffamily\normalsize\bfseries] at (7.0, -0.96) {Data};

\node[font=\sffamily\scriptsize, text=black!45, anchor=north west, text width=3.4cm]
    at (5.3, \descY) {Distributions, overlap,\\dependence, missingness};

\fill[black!45] (5.15, \cBarT) rectangle (5.27, \cBarB);
\node[font=\sffamily\scriptsize\bfseries, text=black!70, anchor=west] at (5.4, \cLblY) {Similarity condition};
\node[font=\sffamily\scriptsize\itshape, text=black!40, anchor=north west, text width=3.3cm]
    at (5.4, \cExY) {e.g.\ ``Study attributes do not explain the effects''};

\fill[black!45] (5.15, \dBarT) rectangle (5.27, \dBarB);
\node[font=\sffamily\scriptsize\bfseries, text=black!70, anchor=west] at (5.4, \dLblY) {Dissimilarity function};
\node[font=\sffamily\scriptsize\itshape, text=black!40, anchor=north west, text width=3.3cm]
    at (5.4, \dExY) {e.g.\ meta-regression};

\draw[rounded corners=3pt, line width=0.8pt]
    (10.0, \cardtop) rectangle (14.0, \cardbot);
\fill[black!10, rounded corners=1pt] (10.15, \hTop) rectangle (13.85, \hBot);
\node[font=\sffamily\normalsize\bfseries] at (12.0, -0.96) {Model};

\node[font=\sffamily\scriptsize, text=black!45, anchor=north west, text width=3.4cm]
    at (10.3, \descY) {Prediction, causal structure,\\transferability};

\fill[black!45] (10.15, \cBarT) rectangle (10.27, \cBarB);
\node[font=\sffamily\scriptsize\bfseries, text=black!70, anchor=west] at (10.4, \cLblY) {Similarity condition};
\node[font=\sffamily\scriptsize\itshape, text=black!40, anchor=north west, text width=3.3cm]
    at (10.4, \cExY) {e.g.\ ``True effects narrow enough''};

\fill[black!45] (10.15, \dBarT) rectangle (10.27, \dBarB);
\node[font=\sffamily\scriptsize\bfseries, text=black!70, anchor=west] at (10.4, \dLblY) {Dissimilarity function};
\node[font=\sffamily\scriptsize\itshape, text=black!40, anchor=north west, text width=3.3cm]
    at (10.4, \dExY) {e.g.\ $\tau^2$, prediction interval};

\draw[arr, line width=1pt] (4.0, -2.6) -- (5.0, -2.6)
    node[midway, above, plabel] {pass};
\draw[arr, line width=1pt] (9.0, -2.6) -- (10.0, -2.6);

\node[font=\sffamily\scriptsize, text=black!50, anchor=north west, text width=3.2cm,
      align=left] at (14.8, -0.5)
    {\textbf{Gate} (double border)\\[2pt]
     Must pass before\\downstream checks\\are meaningful.\\[3pt]
     Which subspaces gate is\\set by the task. Shown:\\the running example,\\a meta-analysis.};

\node[font=\sffamily\scriptsize, text=black!45, anchor=west] at (0.3, -5.55)
    {Each assessment yields a status:};
\fill[black!60] (5.6, -5.55) circle (3.5pt);
\node[font=\sffamily\scriptsize, text=black!50, anchor=west] at (5.85, -5.55) {met};
\draw[black!50, line width=0.8pt] (6.8, -5.55) circle (3.5pt);
\node[font=\sffamily\scriptsize, text=black!50, anchor=west] at (7.1, -5.55) {assumed};
\node[font=\sffamily\scriptsize, text=black!50, anchor=west] at (8.65, -5.55)
    {\textsf{\textbf{\texttimes}}\; not met};

\draw[rounded corners=4pt, line width=0.9pt, fill=black!4]
    (0, -5.95) rectangle (14.0, -8.3);

\node[font=\sffamily\footnotesize\bfseries, anchor=west] at (0.3, -6.17)
    {Recommendation};
\node[font=\sffamily\scriptsize\itshape, text=black!40, anchor=east] at (13.7, -6.17)
    {ordered by severity};

\foreach \x/\txt/\sub in {%
    1.5/{Integration\\[-1pt]not recommended}/{gate \textsf{\textbf{\texttimes}}},
    4.25/{Integration with\\[-1pt]Remediation}/{gate \textsf{\textbf{\texttimes}} (remediable)},
    7.0/{Assumption-based\\[-1pt]Integration}/{any \raisebox{1pt}{\tikz\draw[black!50,line width=0.6pt] (0,0) circle (2.5pt);}},
    9.75/{Integration with\\[-1pt]Modifications}/{graded \textsf{\textbf{\texttimes}}},
    12.5/{Unconditional\\[-1pt]Integration}/{all \tikz\fill[black!60] (0,0) circle (2.5pt);}%
} {
    \draw[rounded corners=2pt, black!40, line width=0.5pt, fill=white]
        (\x-1.3, -6.4) rectangle (\x+1.3, -7.25);
    \node[font=\sffamily\fontsize{7.5}{8.5}\selectfont, align=center] at (\x, -6.82) {\txt};
    \node[font=\sffamily\scriptsize, text=black!40, align=center, text width=2.2cm] at (\x, -7.75) {\sub};
}

\end{tikzpicture}%
}%
\caption{%
\textbf{The Similarity Chain.}
The \emph{analytical task} determines which similarity \emph{subspaces} (Design, Data, Model) must be assessed, in what order, and which are \emph{gates} (double border) or graded checks (single border). The configuration shown is that of the running example, a meta-analysis (Section~\ref{sec:working_chain}): which subspaces gate is a property of the task, not a fixed feature of the framework, and other tasks gate on different subspaces or on none.
Each subspace carries a \emph{similarity condition} and a \emph{dissimilarity function} (accent bar).
Each assessment yields one of three statuses: met (\textbullet), assumed (\raisebox{0.5pt}{\textopenbullet}), or not met (\texttimes).
Gates must pass before downstream assessments proceed.
The pattern of statuses yields one of five \emph{recommendations}, ordered by severity.%
}
\label{fig:similarity-chain-overview}
\end{figure}
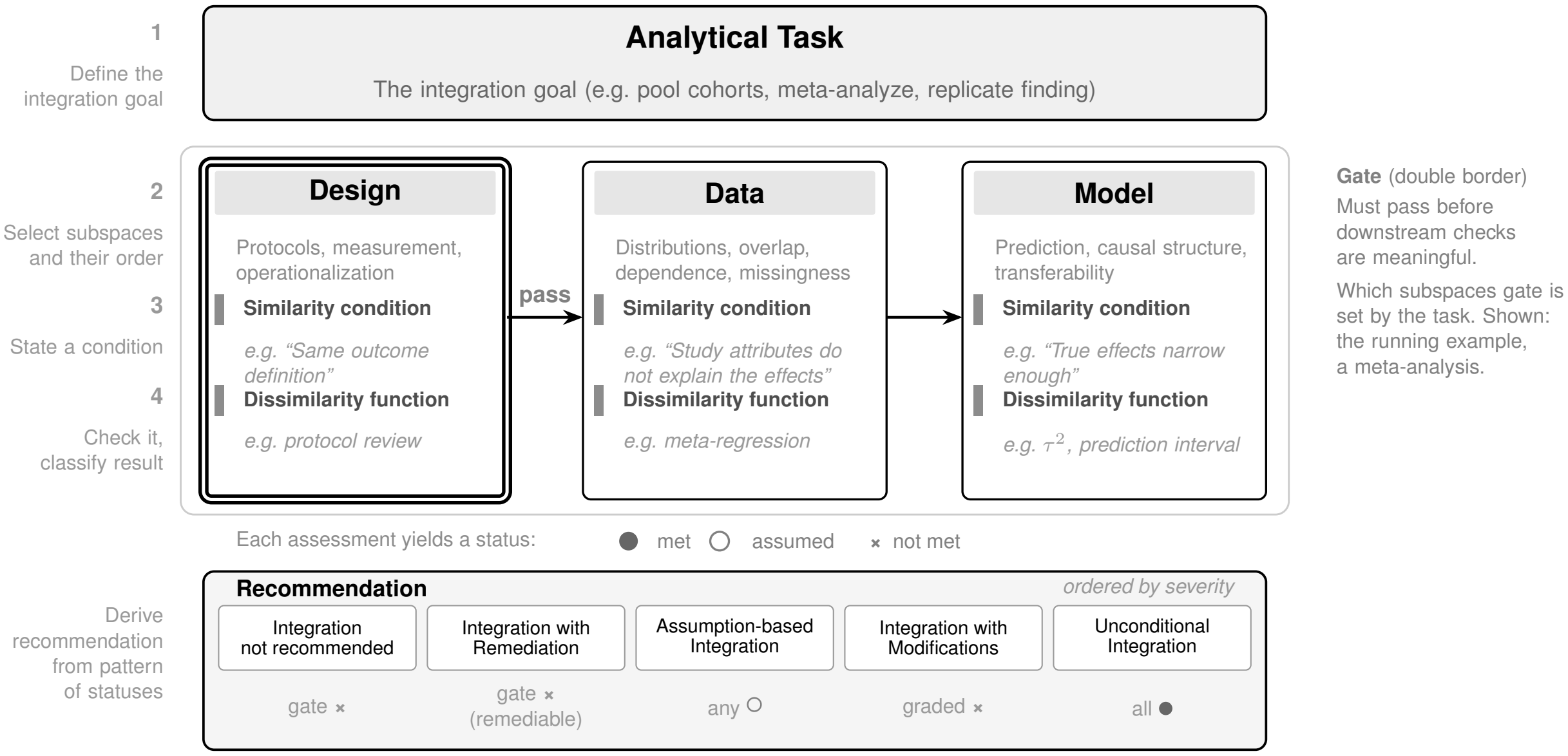

%% file: content/02_similarity_chain/gate_logic.tex
\subsection{Gates and the order of assessment}
\label{sec:gate_logic}

The task determines the order in which the subspaces are assessed. Some subspaces can act as \emph{gates}, drawn with a double border in Figure~\ref{fig:similarity-chain-overview}. A gate is a subspace, whose condition must be met, or explicitly assumed and recorded, before the results of the downstream subspaces can be interpreted as evidence for integration. A gate \emph{passes} when its condition is met or assumed. The others are \emph{graded checks}: if the condition of such a subspace is not met, the estimate changes in value but still refers to the same quantity. A gate that is not met renders downstream comparisons ill-defined (comparing quantities that do not correspond) rather than merely imprecise (estimating the right quantity with limited certainty). If outcomes are defined differently across sites (a design gate not met), no amount of covariate overlap or model agreement can carry the integration claim.

Gating rests on a definition, not on an empirical claim. Two contexts are \emph{comparable} when the quantities being compared measure the same construct in both. They are \emph{similar} when those quantities are also close. Two surveys may both record smoking, for example, but one asks whether people smoke now and the other whether they have ever smoked. A comparison of smoking rates across the two surveys then compares two different quantities. Any dissimilarity between the rates is ill-defined rather than imprecise, and more data would not make it meaningful. The same holds for a model fitted across both surveys with smoking as a predictor. Comparability either holds or it does not, and a gate establishes it. Similarity, in contrast, is a matter of degree, and a dissimilarity function measures how far apart the contexts are. The two failures therefore differ in kind. A large dissimilarity means the answer is far from what one hoped, and weighting, adjustment or a narrower estimand may still address it. A failed gate means the number computed was never an answer to the question asked. Not every such number is ill-defined. Sometimes the diagnostic can be computed and its value is well defined, but it cannot answer the question the task asks. If every cohort in a pool records death at three months while the target records it at six, for example, the cohorts agree with one another, and a check of their agreement is valid but says nothing about whether the pooled model fits the target. The result is then uninformative rather than ill-defined.

The order of assessment within a similarity chain follows from this observation canonically. Each assessment rests on the result of the previous assessment. Assessing data similarity before the design gate cannot produce a provisional answer that the gate later can support. It produces a number whose meaning is ill-defined or, where the estimand is unchanged, a number that is well defined but uninformative about the question. Where one check presupposes another, the order is therefore a constraint, not a workflow recommendation. Three orders are often conflated here. The condition must precede the measure, because a measure has no interpretation without a condition; this is a semantic constraint. A gate must precede the downstream checks, because the downstream quantities presuppose the upstream estimand; this is an epistemic constraint and yields a partial order. The order among graded checks is not a constraint as distributional and predictive checks do not presuppose each other, and the catalog fixes their order only so that reports are comparable. Only the first two are constraints in the sense used here. A failed gate leaves no scale on which to read the other results as evidence about the task, so nothing can offset it.

Which subspaces act as gates is set by the task, not by the framework, and the configuration in Figure~\ref{fig:similarity-chain-overview} shows one task's arrangement. A subspace is a gate when its condition decides what the downstream results measure. It is a graded check when its condition only changes their values. In a meta-analysis of effect estimates, the outcome definition fixes what each trial's effect refers to. Thus, operational equivalence of the outcome is the gate. Differences in the composition of the trial populations move the effects without changing what they mean, so evidence compatibility is a graded check. Because the gate is fixed by the quantity the task relies on, a gate status is reported per estimand rather than once per pair of sources. We provide gate sequences for twenty tasks in the supplemental information (Section~B).

Where a gate fails, downstream dissimilarities can carry no information about the question asked, no matter how reassuring their values look. Vice versa, the size of a dissimilarity may not predict its consequence: a large graded difference can be provably harmless, while a gate-level difference invalidates the comparison regardless of how small the numbers look. In Section~\ref{sec:validation}, we will demonstrate how these two statements hold in two simulations on real data, one that pools cohorts for a prediction model and one that combines trials in a meta-analysis. In both, we inject differences of known kind and size, and then analyze the consequences for the data integration tasks. Section~\ref{sec:validation} also reports a user study.

%% file: content/02_similarity_chain/chain_recommendation.tex
\subsection{Recommendation}
\label{sec:recommendation}

The chain ends in a \emph{recommendation}, derived from the pattern of statuses. Given the recorded statuses and the recorded judgments about remediation, the recommendation is deterministic as it follows from the first matching rule below, and the rules are listed in order of decreasing severity of violation.
\begin{enumerate}
    \item \textbf{Integration not recommended} (gate not met, no remediation available): An upstream gate condition fails irreparably. Downstream assessments are ill-defined and the integration cannot be recommended in its current form.
    \item \textbf{Integration with Remediation} (gate not met, remediation available): A gate condition fails, but a specific structural remedy exists (e.g., restricting to a subpopulation where operationalization aligns, or harmonizing outcome definitions). Integration is conditional on the remediation being valid.
    \item \textbf{Assumption-based Integration} (gate or graded check assumed): The condition of a gate or a graded check cannot be established from the available evidence. Either the sample is too small for a check with the power to detect a relevant difference or, more often, part of the process is unknown: undocumented aspects of the data-generating process, unmeasured confounders, or missing protocol information at one of the sites. Integration rests on assumptions that must be reported and, where possible, subjected to sensitivity analysis.
    \item \textbf{Integration with Modifications} (graded check not met): All gates pass, but a graded check fails. An analytical adjustment (e.g., recalibration, inverse probability weighting) or a scope restriction (e.g., limiting to the overlapping covariate region) addresses the mismatch. Unlike remediation, the failure here is quantitative rather than structural: the compared quantities are well-defined but misaligned.
    \item \textbf{Unconditional Integration} (all conditions met): The available evidence establishes every similarity condition. Proceed with standard integration.
\end{enumerate}
The severity ordering ranks violations, not risks. In practice, Assumption-based Integration with an assumed gate may carry more risk than Integration with Modifications based on a failed graded check that has a known fix. Which procedure carries more risk depends on how much the assumed gate matters for the task. The label names the most severe violation; it does not erase the others. Every condition that is not met is recorded beside the label, including a failed graded check that an assumed condition outranks. The report template therefore carries the recommendation together with the required modifications, the assumption inventory and the gate remediations.

%% file: content/03_working_the_chain/_working_chain.tex
\section{Working Through the Chain}
\label{sec:working_chain}

The similarity chain requires researchers to specify similarity in an ordered sequence, and each link constrains the next. This section works through the four links on the example of a meta-analysis.

Meta-analysis defines eligibility before pooling, quantifies heterogeneity, and limits interpretation where dissimilarity cannot be explained. However, it does not order those assessments by what the pooled estimate is for. The chain therefore adds an order for the assessments that meta-analysis already performs (Section~\ref{sec:gate_logic}).

The running example is a meta-analysis of the safety of clozapine relative to other antipsychotics in schizophrenia \cite{pinioti_examining_2025}, intended to support treatment recommendations. Table~\ref{tab:chain-meta-analysis} sets out the full chain, and the remainder of this section works through it link by link, ending at the recommendation the assessments produce.

\begin{table}[ht]
    \centering
    \caption{\textbf{The similarity chain for the clozapine safety meta-analysis example.}}
    \label{tab:chain-meta-analysis}
    \begin{tabular}{>{\raggedright\arraybackslash}p{0.15\linewidth}>{\raggedright\arraybackslash}p{0.15\linewidth}>{\raggedright\arraybackslash}p{0.3\linewidth}>{\raggedright\arraybackslash}p{0.3\linewidth}}
        \toprule
        \textbf{Analytical task} & \textbf{Subspace} & \textbf{Similarity condition} & \textbf{Dissimilarity function} \\
        \midrule
        \multirow{3}{=}{Pool mortality risk ratios across clozapine trials to support a treatment recommendation} & Design (Gate) & \textbf{Operational equivalence:}\newline Population, interventions, comparator treatments, outcomes, and study design defined comparably across studies. & Screening of each trial against the review's eligibility criteria (title, abstract, full text) \cite{higgins_selecting_2008, oconnor_defining_2008, lefebvre_searching_2008}. \\
        \addlinespace
        & Data & \textbf{Evidence compatibility:}\newline Study and population attributes that vary across the included trials do not systematically explain differences in observed effects. & Subgroup analyses, meta-regression, funnel plot asymmetry \cite{thompson_explaining_1999, deeks_analysing_2008, sterne_addressing_2008}. \\
        \addlinespace
        & Model & \textbf{Synthesis adequacy:}\newline The distribution of true effects is narrow enough for the pooled summary to support the stated recommendation. & Between-study variance $\tau^2$ and prediction interval \cite{dersimonian_meta-analysis_1986, higgins_quantifying_2002, riley_interpretation_2011}. \\
        \midrule
        \multicolumn{4}{p{0.95\linewidth}}{\textbf{Recommendation: Assumption-based Integration.} The design gate rests on protocol documents and is met. Evidence compatibility is assumed, because with few deaths per trial the meta-regression has too little power to detect a relevant moderator. The reported $\tau^2 = 0.0024$ is stated alongside this assumption and does not replace it.} \\
        \bottomrule
    \end{tabular}
\end{table}

\input{content/03_working_the_chain/chain_decision}
\input{content/03_working_the_chain/chain_subspace}
\input{content/03_working_the_chain/chain_condition}
\input{content/03_working_the_chain/chain_measure}
\input{content/03_working_the_chain/chain_recommendation}

%% file: content/03_working_the_chain/chain_decision.tex
\subsection{Analytical task}
\label{sec:chain_decision}

For the clozapine example, the task is to pool mortality risk ratios to support a treatment recommendation. The task stated with its decision determines the order of assessment: design acts as a gate, followed by data and finally model.

%% file: content/03_working_the_chain/chain_subspace.tex
\subsection{Subspace}
\label{sec:chain_subspace}

The task determines the relevant subspaces and their adequate order. The design subspace asks whether the included trials \emph{could} generate comparable data: whether populations, interventions, comparators, outcomes and study designs are defined comparably. Divergences in study protocols, such as a different outcome definition, often cannot be repaired by statistical means, which is why design is the gate for a meta-analysis. The data subspace asks whether the effects the trials \emph{did} observe differ systematically in relevant attributes. Importantly, an apparent difference may reflect sampling variation rather than a difference between populations, so a dissimilarity function reported without an interval is difficult to act on, in particular in small samples. The model subspace asks whether the synthesis model, here a random-effects model, supports the intended pooled interpretation. A random-effects mean is an incomplete summary: when the distribution of true effects is wide, the mean alone can mislead \cite{higgins_re-evaluation_2009, riley_interpretation_2011}. Two data sources can hold indistinguishable covariate distributions and still differ if comparable individuals stand in different relationships to the outcome.

%% file: content/03_working_the_chain/chain_condition.tex
\subsection{Similarity condition}
\label{sec:chain_condition}

In the clozapine similarity chain, the design condition is \emph{operational equivalence}: the trials measure the same constructs on the same scales, with populations, interventions, comparators, outcomes and study designs defined comparably. The condition is closely related to measurement invariance \cite{Vandenberg2000} and often only partly testable, because much of the relevant information lies in protocols rather than in observed data. The data condition is \emph{evidence compatibility}: attributes that vary across the included trials, such as dose or the male percentage, do not systematically explain differences in observed effects. The model condition is \emph{synthesis adequacy}: the distribution of true effects is narrow enough for the pooled summary to support the stated recommendation.

%% file: content/03_working_the_chain/chain_measure.tex
\subsection{Dissimilarity function}
\label{sec:chain_measure}

In the clozapine chain, the dissimilarity function at the design level screens each trial against the review's eligibility criteria at title, abstract and full text \cite{higgins_selecting_2008, oconnor_defining_2008, lefebvre_searching_2008}, which constitutes a documentary assessment. The dissimilarity function at the data level is constituted by subgroup analyses, meta-regression and funnel plot asymmetry \cite{thompson_explaining_1999, deeks_analysing_2008, sterne_addressing_2008}. The dissimilarity  function at the model level is the between-study variance $\tau^2$ with its prediction interval \cite{dersimonian_meta-analysis_1986, higgins_quantifying_2002, riley_interpretation_2011}.

%% file: content/03_working_the_chain/chain_recommendation.tex
\subsection{Recommendation}
\label{sec:chain_recommendation}

In our running example, the pooled mortality risk ratio was $1.01$ (95\% CI $0.50$ to $2.01$), with $\tau^2 = 0.0024$ and $I^2 = 0$ (the share of observed variation in excess of chance \cite{higgins_quantifying_2002}) across the 11 trials contributing mortality. Meta-regression on the two moderators the authors pre-specified, male percentage and mean clozapine dose, showed no significant impact on the overall result. Low observed heterogeneity is, however, not a demonstration that the underlying studies are homogeneous. For example, study characteristics outside the scope of the search strategy remain unmeasured. The trial reports establish the design gate, which is met. Evidence compatibility is assumed, because with few deaths per trial the meta-regression has too little power to detect a relevant moderator. As such, the chain yields Assumption-based Integration. The pooled estimate is interpretable only under an assumption that has to be stated and carried into the interpretation, and the reported $\tau^2$ accompanies rather than replaces it.

Section~A of the supplemental information works six further tasks through the chain in the same way. Three come from clinical research: prognostic models across two trial centers, a trial emulated with real-world data, and competing-risks readmission pathways after prostate-cancer surgery. The other three come from single-cell genomics, two-photon imaging, and mortality statistics.

%% file: content/05_validation/_validation.tex
\section{Empirical Validation}
\label{sec:validation}

\input{content/05_validation/validation}

%% file: content/05_validation/validation.tex
The similarity chain is a protocol: an analyst states the task, works through the links the task requires, and reaches one of five recommendations (Section~\ref{sec:similarity_chain}). In this section, we will demonstrate the utility of the similarity chain. The chain should direct attention to the differences that matter. Where its evidence can see a difference, a harmful difference should stop the integration as it stands and a harmless one should not; where it cannot see it, it should record the condition as assumed rather than as met. The chain should also improve on the state-of-the-art, which we call the "usual check". For each task, we took the usual check from the methodological literature on that task and fixed it before the simulations ran. A protocol also helps only if analysts use it, so we ask as well whether the chain changes what analysts check.

Testing the recommendations needs cases in which the bias every difference causes is known, and real data rarely provide them. Suppose every cohort in a pool records death at three months while the target records it at six. The cohorts agree with one another, so a check of their agreement has little to find, yet the pooled model misleads the target. In real data, nobody could say which difference caused the failure. A plasmode study supplies the known answer \cite{Franklin2014plasmode}. It keeps the covariates of a real dataset and generates the outcomes from a model we set, so the correct result is known. It then injects one difference of known kind and size, harmful or harmless, into some of the sources and measures the bias: the change in the target's result against the same analysis without the injection. For each integration, we compare the chain's recommendation and the usual check's verdict with the bias.

Two plasmodes give a first test, in two tasks and for differences we chose. Section~\ref{sec:gate_pooling} pools cohorts for a small target, and Section~\ref{sec:gate_plasmode} combines trials in a meta-analysis. In both, the chain catches a harmful difference before any outcome is analyzed, provided a codebook or the coding of a variable reveals it. If every cohort in the example above records death at three months instead of the target's six, and no codebook says so, no check we ran catches the difference reliably, the chain included. Section~\ref{sec:walkthrough} reports a user study: consulting statisticians at the Institute of Medical Biometry and Statistics in Freiburg received cases from both plasmodes and wrote check plans, first unaided and then with the chain's specification. We ran each plan against the known answer.

\subsection{Pooling cohorts for a small target: a plasmode on the IMPACT database}
\label{sec:gate_pooling}

The IMPACT database \cite{Steyerberg2008}, in the 15-study version analyzed by Steyerberg et al.\ \cite{Steyerberg2019} and released in the R package metamisc \cite{metamisc}, holds 11,022 patients with traumatic brain injury from 15 studies enrolled between 1984 and 2004, with eight admission predictors and 6-month mortality. The task is to fit a mortality model for a target study whose sample size is too small to support such a mortality model. The model pools the other fourteen studies, which we call the donors. The target's data are a random slice of up to 120 patients (50 in the smallest target study), and the rest of the target study is held out as the known answer. Each such division of a target study is a split. Outcomes are generated from a logistic regression fitted to the real data, with each study's own baseline risk and predictor effects common to all studies, so that in the clean state the sources differ only in real case-mix and real baseline risk. We inject seven differences into the donors, one at a time (Table~\ref{tab:pool-injections}). Five go into half or all of the donors, and two benign differences go into all of them. Bias is the change in the calibration slope on the target's held-out patients, relative to the clean pool on the same split. The calibration slope is the slope of a logistic regression of the held-out outcomes on the pooled model's linear predictor. Below 1, the predictions are too extreme.  Five target studies with ten slices each, across all conditions and magnitudes, give 1,950 evaluations. The supplemental information lists every condition and magnitude (Section~D).

\begin{table}[ht]
    \centering
    \caption{\textbf{Differences injected into the donors.} The supplemental information gives every magnitude (Section~D).}
    \label{tab:pool-injections}
    \footnotesize
    \begin{tabular}{@{}lp{0.68\linewidth}@{}}
    \toprule
    Difference & What the donors do \\
    \midrule
    \multicolumn{2}{@{}l}{\emph{Injected into half or all donors}} \\
    Outcome time & Record the outcome at 3 instead of 6 months, with or without saying so in the codebook \\
    Age cap & Cap age at an upper limit \\
    Collapsed coding & Collapse the motor score or the CT classification to two levels, recorded under the original codes so that the variable looks unchanged \\
    Measurement error & Measure age with error \\
    Drift & Age affects mortality more strongly in their data \\
    \midrule
    \multicolumn{2}{@{}l}{\emph{Benign, injected into all donors}} \\
    Age restriction & Include only patients above an age limit \\
    Reversed coding & Reverse the order of the motor score and declare the mapping \\
    \bottomrule
    \end{tabular}
\end{table}

Two standard dissimilarity diagnostics serve as the usual check. First, a pooling analyst reports covariate balance between the target slice and the pooled donors, read as the maximum standardized difference \cite{Degtiar2023, Stuart2011}. Second, an individual-participant-data meta-analyst reports the likelihood-ratio test of interactions between study and four predictors (age, motor score, pupils, CT class) among the donors, which asks whether the donors share these effects \cite{Steyerberg2019, Debray2013}. A check signals when its statistic crosses its threshold, for a test when it rejects at the 5\% level. Because the IMPACT studies differ in case-mix, the balance check signals in every clean split, so we score its increase over the clean state. The interaction test runs at a nominal level of 5\% and has a false-positive rate of 10\% in clean splits.

The chain checks the design first, before any outcome is modeled. It compares the outcome definitions in the codebooks, and it reads two traces that a silent recoding leaves in the data. When a donor collapses a score but keeps the codes, some levels never occur in that donor although the other donors use them. When a donor caps age, many values pile up at one maximum below the target's range. If the design check finds nothing, the chain's predictive check compares the pooled model with the target: it signals when the calibration slope on the target slice lies outside 0.7 to 1.3. With so few patients, this check signals in 24\% of clean splits, so it is weak. Where the codebooks agree, the chain records the outcome definition as met. The predictive check is assumed in every pool, because a slice of at most 120 patients gives it too little power. No pool can therefore reach a better recommendation than Assumption-based Integration. The chain table and the thresholds for both traces are in the supplemental information (Table~S3).

Table~\ref{tab:pool-catch} gives the catch and miss record for one magnitude of each injection, the largest except for drift and the age restriction. The chain's advantage lies in the differences that the sources reveal. Three harmful differences do: the declared 3-month outcome, the collapsed motor score and the collapsed CT classification. The chain catches each of them in every split. The interaction test signals in 8 to 12\% of these splits, close to its false-positive rate of 10\%. Balance catches the collapsed codings in 74\% and 54\% of splits and misses the changed outcome entirely. The chain also produces fewer false positives. When the donors are restricted to patients over 40, balance signals in every split although the restriction causes no bias, while the chain's design check stays silent and its recommendation does not change. The capped age illustrates the second claim of Section~\ref{sec:gate_logic}: a difference can be obvious and still harmless. The chain catches the cap in every split, yet the fitted age effect barely changes, so the chain recommends harmonizing the cap rather than refusing to pool.

\begin{table}[ht]
    \centering
    \caption{\textbf{Catch and miss on the pooling plasmode.} Means over five target studies with ten slices each. Bias is the change in the target's held-out calibration slope against the clean pool. Each check column gives the share of splits in which the check signals. Balance signals when the maximum standardized difference rises by more than 0.10 over the clean state. Agreement is the likelihood-ratio test of study-by-predictor interactions among the donors at $p < 0.05$. Design is the chain's design check. No pool reaches a better recommendation than Assumption-based Integration, because the target slice is too small for the predictive check.}
    \label{tab:pool-catch}
    \footnotesize
    \setlength{\tabcolsep}{4.5pt}
    \begin{tabular}{@{}llrrrrl@{}}
    \toprule
    & & & \multicolumn{3}{c}{Share of splits signaling} & \\
    \cmidrule(lr){4-6}
    Injected difference & Donors & Bias & Balance & Agreement & Design & Recommendation \\
    \midrule
    none (control) & --- & $0.00$ & 0.00 & 0.10 & 0.00 & Assumption-based \\
    3-month outcome, undocumented & all & $+0.25$ & 0.00 & 0.20 & 0.00 & Assumption-based \\
    3-month outcome, undocumented & half & $+0.10$ & 0.00 & 0.52 & 0.00 & Assumption-based \\
    3-month outcome, declared & all & $+0.24$ & 0.00 & 0.12 & 1.00 & Not recommended \\
    motor score collapsed, codes reused & all & $-0.24$ & 0.74 & 0.12 & 1.00 & Remediation \\
    CT class collapsed, codes reused & all & $-0.11$ & 0.54 & 0.08 & 1.00 & Remediation \\
    age top-coded at 50 & all & $-0.04$ & 0.00 & 0.14 & 1.00 & Remediation, harmless \\
    age measurement error, SD 15 & all & $+0.03$ & 0.00 & 0.14 & 0.00 & Assumption-based \\
    age effect doubled in donors & all & $-0.20$ & 0.00 & 0.12 & 0.00 & Assumption-based \\
    age effect doubled in donors & half & $-0.08$ & 0.00 & 1.00 & 0.00 & Assumption-based \\
    benign: donors restricted to age $>$ 40 & all & $-0.01$ & 1.00 & 0.16 & 0.00 & Assumption-based \\
    benign: motor order reversed, declared & all & $-0.24$ / $0.00$ & 0.00 & 0.10 & 0.00 & Remediation (map) \\
    \bottomrule
    \end{tabular}
\end{table}

The interaction test reads disagreement between donors, so it misses a difference that every donor shares. For a doubled age effect, it signals in 12\% of splits when every donor has it, close to its false-positive rate of 10\%, but in every split when half do. At half share, the test thus catches a difference the chain misses, because the chain's predictive check compares the pooled model with the target, not the donors' predictor effects with one another. Balance reads only case-mix. Its increase is zero for the changed outcome, the measurement error and the drift, so no threshold would catch them.

The chain needs the sources to reveal a difference. When the codebook is silent about the 3-month outcome, the chain catches it in no split, although the bias is almost the same as when the codebook declares it (0.25 and 0.24). Drift escapes the chain as well. A doubled age effect in every donor lowers the calibration slope by 0.20 and is invisible to balance, to the design check and to the interaction test. With at most 120 patients, the check of the pooled model sees it only partly: it signals in 42\% of these splits, against a false-positive rate of 24\%. For both, the chain gives the same recommendation as for the clean pool, Assumption-based Integration, and cannot tell these pools apart from the clean one. Nothing a small target can compute sees a difference in the outcome model that all its sources share, and we report this as a limit of the chain. The supplemental information reports the five predictions we wrote down before the grid ran, of which one was met as written (Table~S4).

\subsection{Combining trials measured on different instruments: a plasmode on depression scales}
\label{sec:gate_plasmode}

The second plasmode takes the task of the running example, meta-analysis, and varies only how the outcome is measured. The patients come from a public breast-cancer cohort ($n = 2{,}982$) \cite{Royston2013, survival_package}. We use only their covariates, which give a severity score, so that patients differ as real patients do. From them we draw twelve trials of 100 patients per arm that differ in baseline severity, apply a known treatment effect on the scale of a depression rating instrument, and pool the trials as standardized mean differences. We then convert each trial to a second instrument with probability one half. The second instrument differs from the first in one of five ways. It follows the published map between the Hamilton scale and the second edition of the Beck Depression Inventory \cite{Furukawa2019}, interpolated between the map's anchor points, and this map is markedly non-linear. It coarsens the scale into fewer categories, caps the scale at a ceiling, adds measurement error, and measures a partly different construct. Bias is the difference of the pooled estimate from the same pooling with every trial on the first instrument, with the same patients, the same effect, and the same noise. The supplemental information gives the design in full (Section~D.2).

The usual check is the between-study heterogeneity that a meta-analyst reads after pooling \cite{higgins_quantifying_2002, deeks_analysing_2008}. The check signals when $I^2$ exceeds $0.5$, and a pooled estimate with low $I^2$ is reported as consistent. Where instrument differences are examined at all, they enter as a subgroup contrast, which again asks whether the trials disagree.

The chain checks the design first, before any outcome is pooled, and reads how the instruments differ from their documentation and from studies that rated patients on both. Its gate asks whether the two instruments measure the same construct. If they do not, the pooled effect averages two quantities and estimates neither, and the chain does not recommend pooling. Its graded check asks whether one scale is a smooth monotone rescaling of the other with comparable measurement error. If it is not, the pooled effect estimates the right quantity with a bias that measurement-error adjustment or restriction can address, and the chain recommends pooling with modifications. Only a smooth monotone rescaling of the same construct permits pooling without further work. The chain table is in the supplemental information (Table~S5).

Table~\ref{tab:instr-kind} shows the chain's advantage. Of eleven conditions, the chain clears the one without bias and flags the ten with bias. The usual check signals in three of the ten and stays silent through biases as large as $15\%$. The harmless condition is the published map. Although the map is markedly non-linear, pooling across it gives a bias of $0.0\%$, and the bias stays within $2.5\%$ across every setting we varied. A standardized mean difference survives such a rescaling, because the mean difference and the standard deviation change by about the same factor. The chain also separates the ten biased conditions into two kinds. Where the construct diverges, it refuses to pool, and the biases are $5$ to $25\%$. Where the scale is coarsened, capped or noisier, it sends the pooling to modification, and the biases are $3$ to $25\%$. The size of the bias does not tell the two kinds apart, as the second claim of Section~\ref{sec:gate_logic} states.

\begin{table}[ht]
    \centering
    \caption{\textbf{Bias of the pooled estimate by how the instruments differ.} Each of the twelve trials uses the second instrument with probability one half. Bias is the difference from the same pooling with every trial on the first instrument, in percent of that pooled estimate. $I^2 > 0.5$ marks the conditions in which the usual check signals. The recommendation is the chain's, derived from the instrument documentation and from studies that rated patients on both instruments.}
    \label{tab:instr-kind}
    \footnotesize
\begin{tabular}{@{}lrcl@{}}
\toprule
How the instruments differ & Bias & $I^2 > 0.5$ & Recommendation \\
\midrule
Smooth monotone rescaling (published map) & $0.0\%$ & --- & Unconditional \\
Coarsened to seven categories & $+3.1\%$ & --- & Modifications \\
Ceiling at 22 points & $+3.4\%$ & --- & Modifications \\
Partly different construct ($r = 0.9$) & $+5.2\%$ & --- & Not recommended \\
Coarsened to four categories & $+8.1\%$ & --- & Modifications \\
Additional measurement error ($\mathrm{SD}=4$) & $+8.5\%$ & --- & Modifications \\
Ceiling at 16 points & $+12.3\%$ & --- & Modifications \\
Partly different construct ($r = 0.7$) & $+15.1\%$ & --- & Not recommended \\
Additional measurement error ($\mathrm{SD}=9$) & $+22.2\%$ & signals & Modifications \\
Partly different construct ($r = 0.5$) & $+25.0\%$ & signals & Not recommended \\
Dichotomized & $+25.3\%$ & signals & Modifications \\
\bottomrule
\end{tabular}
\end{table}

When all trials, rather than about half, add measurement error, the bias grows to $45\%$ while $I^2$ returns to its clean value ($0.10$ against $0.09$), so the most biased pool looks the most consistent (Table~S6). The chain flags this pool, because it reads the instrument of each trial rather than the disagreement between trials, and no threshold on $I^2$ would catch it.

In Table~\ref{tab:instr-kind}, every condition the chain clears is unbiased, every condition it sends to modification estimates the right quantity but with a bias, and every condition it refuses estimates a quantity nobody asked for.

\subsection{Statisticians with and without the specification: a user study}
\label{sec:walkthrough}

The plasmodes show which check catches each difference. The user study asks whether statisticians include these checks when they plan an analysis, first without the chain and then after reading its specification.

Statisticians from the statistical consulting service of the Institute of Medical Biometry and Statistics, University of Freiburg, took an online survey in October 2026. Each participant worked two cases, each on a different packet. A packet holds a task text, a descriptive table and the codebooks of the sources. Four packets come from the IMPACT plasmode and two from the instrument plasmode. One packet is clean, one carries a benign difference, three carry a harmful difference that their documentation states, and one carries a harmful difference that its documentation hides. Participants were not told that any packet contained a difference. For each case, they wrote a check plan of up to five ordered items: what they would check, which result would make them act, and what they would then do. The first case was unaided (the control arm). Before the second (the assisted arm), they read the chain's specification for the task: its catalog entry in plain language, the same for every packet of the task. Each participant thus served as their own control, with a different packet in each arm. The order was fixed rather than crossed over, because a participant who has seen the specification cannot work unaided again. The supplemental information describes the packets, the schedule and the specification (Section~D.3).

Two authors (MB, MP), blind to participant and arm, mapped each item to one of twelve check classes, such as the outcome definition read from the documentation or covariate balance. A matrix fixed before any response was read states, for every class and packet, whether a check of that class catches the difference. The first item that would change the analysis decides which analysis runs, and we run it. The primary outcome is residual bias: the difference between the analysis that runs and the same analysis on the packet before injection. Because few assisted plans were written for an injected packet, we also ran every plan on the injected packets of its task that a check could catch. We added this counterfactual coverage to our internal protocol after the survey closed and before either rater mapped any item, and we reported it as exploratory. All analyses are descriptive. The supplemental information reports the seven expectations stated before any response was read, each as met or not.

Thirteen survey records gave consent. Seven of them stopped before the practice page that preceded the first case, five completed both cases, and one completed the control case only, which gives eleven plans with 25 items. The two raters agreed on the class of 18 of the 25 items (Cohen's kappa 0.68). Without the specification, participants rarely planned the check that catches a harmful difference. Of the four control plans for a harmful packet, one contained it. That plan reduced the residual bias from 0.30 to 0.01 in the calibration slope. When we ran every plan on all harmful packets of its task, control plans caught 3 of 10 differences and assisted plans 4 of 8. No participant caught fewer differences with the specification than without it. Two of five participants said the specification partly changed their plan. Both added its coding check, which catches the collapsed motor score. They were also the two participants who caught more with the specification. The assisted case did not take longer: the median was 14 minutes, against 17 unaided.

With six participants, the user study is a pilot. It can show whether unaided plans contain the checks a task requires and whether the specification visibly changes what analysts write. It cannot estimate the size of that change. Plans state intentions, and an analyst with the data in hand may check more. Arm is confounded with order. All packets come from two tasks, so the user study tests whether the specification changes what analysts check within a task, not whether the required checks change with the task.

%% file: content/07_discussion/_discussion.tex
\section{Discussion}
\label{sec:discussion}

\input{content/07_discussion/discussion}

%% file: content/07_discussion/discussion.tex
The validity of any data integration rests on the claim that the sources are similar enough for the task, and in small samples the data cannot reliably check that claim after the fact. The similarity chain makes the claim explicit. Its parts are not new: transportability theory \cite{Bareinboim2016}, distributional diagnostics \cite{Stuart2011, Degtiar2023} and measurement invariance testing \cite{Vandenberg2000} all exist. What the chain adds is the structure that ties them to the task, and the record this structure produces. Its gates fix the order of assessment, and stating the task first leads the analyst to the subspaces the integration requires, even when another comparison is easier to make. Target trial emulation works in a similar way: it makes implicit design choices visible rather than introducing new estimators \cite{hernan_bigdata_2016}.

The validation in Section~\ref{sec:validation} gives a first test of what this structure changes. In both plasmodes, the checks that read agreement between sources stayed near their clean-state rate when every source shared a difference, although such differences caused the most bias. The chain caught every harmful difference that the documentation or the coding of the sources recorded. The size of a difference did not predict its consequence: a large difference between instruments was harmless, and a partial change of construct was not. A difference in the outcome model that all sources share escaped the chain, as it escapes every check a small target can compute, and the chain gave such pools the recommendation it gave the clean pool, Assumption-based Integration. Because we chose the differences, the plasmodes show how the chain behaves, not how often such differences occur in practice.

To make an integration claim reviewable, authors should state the analytical task first. For each required subspace, they should state the condition, report a dissimilarity function and classify the condition as met, assumed or not met. If a gate is not met, the report should name the remediation or state that the integration is not recommended. The report should list the recommendation, every assumed condition and every modification. The user study showed how much a free-text plan leaves to interpretation. Mapping the plans to check classes took two raters and a resolution step, and the raters disagreed on 7 of 25 items. A check stated in the chain's form leaves less to interpret. With such a report, reviewers can ask whether the assessed subspaces are the ones the task requires, whether any gate is merely assumed, and whether a measure from one subspace stands in for a claim about another. In small samples many conditions will be assumed rather than met, and the chain makes the extent of that assumption visible and reviewable.

A static checklist can carry the chain's vocabulary but not its conditional logic: it cannot enforce the order of assessment or show what follows from proceeding past an unmet gate. We therefore provide the chain as an AI \emph{agent skill}, which encodes the task catalog, the gate logic and the recommendation rules. The skill asks for the researcher's task and data constraints and matches them to a catalog entry or builds a custom chain. It then walks through the assessments in order and drafts the recommendation and a report for the methods section. The responsibility for each methodological choice stays with the researcher. The skill itself has not yet been tested with users. The supplemental information describes the skill step by step (Section~E).

Change over time is an open problem. A dissimilarity function may be defined on trajectories without changing the four links, but nothing yet says how often a gate must be re-established. In disease registries and long-running cohorts, what counts as the same construct can change through revised coding, changing standards of care or altered loss to follow-up, so a gate established once need not hold later. A further direction of future research is the task dataset discovery, which has become a key task in a world where more and more data has been made publicly available. The subspaces a task requires could serve as a search filter for data repositories, if their metadata described design, data and model conditions rather than provenance alone.

\subsection*{Conclusion}

Data integration is necessary when individual studies are too small, too narrow or too context-specific for the intended analysis, and its validity rests on a claim about similarity. The similarity chain states the task first, assesses the subspaces in the order the task demands, and derives a recommendation from the pattern of assessments. The result is an auditable record of which conditions were met, which were assumed, and what evidence would change the recommendation, in place of an implicit judgment. The chain directs researchers and reviewers to the question the task poses: whether the sources are similar in the respect the analysis critically depends on.

%% file: content/08_resource_availability/resource_availability.tex
\section*{Resource availability}
\label{sec:resource_availability}

\subsection*{Lead contact}
Requests for further information and resources should be directed to and will be fulfilled by the lead contact, Max Behrens (max.behrens@uniklinik-freiburg.de).

\subsection*{Materials availability}
This study did not generate new physical materials. The resource it describes, the similarity chain with its task catalog, its catalogs of conditions and dissimilarity functions, and its agent skill, is listed under data and code availability.

\subsection*{Data and code availability}
\begin{itemize}
    \item This paper analyzes existing, publicly available data: the IMPACT database as released in the \texttt{metamisc} R package \cite{metamisc}, the Rotterdam breast-cancer cohort as released in the \texttt{survival} R package \cite{Royston2013, survival_package}, the deaths coded under both ICD revisions in the comparability study of the National Center for Health Statistics \cite{Anderson2001}, and the trial-level results reported in the supplementary material of a published meta-analysis \cite{pinioti_examining_2025}. The plasmode datasets are simulated and can be regenerated from the deposited code and seeds.
    \item Participants in the user study consented to their answers appearing in this paper and its supplement under a participant number only. Their individual check plans are not deposited publicly. The packets, survey instruments and scoring matrix are deposited with the code, and aggregated results are in the supplemental information.
    \item The task catalog, the catalogs of conditions and dissimilarity functions, the agent skill, and all original code for the plasmodes and the user study have been deposited at Zenodo and are publicly available at \url{https://doi.org/10.5281/zenodo.24687727} as of the date of publication, under the MIT (code) and CC BY 4.0 (catalogs) licenses. Our internal protocols, with dated changes, are deposited with the code. The agent skill has not yet been evaluated with users: the user study of Section~\ref{sec:walkthrough} tested a plain-language specification drawn from the same catalog.
    \item Any additional information required to reanalyze the data reported in this paper is available from the lead contact upon request.
\end{itemize}

%% file: content/09_declarations/declarations.tex
\section*{Acknowledgments}
This work was funded by the Deutsche Forschungsgemeinschaft (DFG, German Research Foundation) -- Project-ID 499552394 -- SFB 1597. We thank the statisticians who took part in the user study.

\section*{Declaration of interests}
The authors declare no competing interests.

\section*{Declaration of generative AI and AI-assisted technologies in the writing process}
During the preparation of this work, the authors used Claude (Anthropic) to edit text, to write and review analysis code, and to check the manuscript for consistency. After using this tool, the authors reviewed and edited the content as needed and take full responsibility for the content of the publication.

\section*{Supplemental information}
Document S1. Supplemental notes A--F (worked examples, task catalog, catalogs of conditions and dissimilarity functions, details of the validation studies, agent skill, report template), Figures S1--S5, Tables S1--S9, and supplemental references.